%% file: v4_cascading_pendulum_main.tex
\documentclass[aps,prl,reprint,superscriptaddress,amsmath,amssymb,floatfix]{revtex4-2}
\usepackage{graphicx}
\usepackage{bm}
\usepackage[colorlinks=true,allcolors=blue]{hyperref}
\newif\ifarxiv
\arxivtrue

\begin{document}

\title{Turbulent phenomena in a cascading pendulum}

\author{Dmytro Bandak}
\affiliation{Department of Physics, University of Illinois at Urbana-Champaign, Loomis Laboratory of Physics, 1110 West Green Street, Urbana, Illinois 61801, USA}
\author{Alexei Mailybaev}
\affiliation{Instituto de Matem\'atica Pura e Aplicada - IMPA, Rio de Janeiro, Brazil}
\author{Nigel Goldenfeld}
\affiliation{Department of Physics, University of California San Diego, 9500 Gilman Drive, La Jolla, California 92093, USA}

\date{\today}

\begin{abstract}
We introduce the cascading pendulum, an experimentally realizable mechanical system combining coupled pendula with a geometric progression of lengths and masses. Numerical simulations show that it exhibits many of the statistical phenomena thought to be the hallmark of fluid turbulence, including inertial-range intermittency, Eulerian spontaneous stochasticity, a direct energy cascade, and a dissipative anomaly. Intermittency arises through the breaking of scale invariance, while statistical scale invariance is restored for Kolmogorov multipliers due to hidden symmetry. These phenomena, extensively studied in fluids and shell models, arise here solely from constrained mechanics in a simple physical system.
\end{abstract}

\maketitle

Turbulence combines unpredictable motion with organized statistical behavior across scales. One of its sharpest manifestations may be the proposed phenomenon of Eulerian spontaneous stochasticity, so far explored in model systems, in which the dynamics of a multiscale system remains stochastic at finite times as both the small-scale noise and the regularization vanish~\cite{lorenz1969predictability,mailybaev2016inviscid,mailybaev2016velocity,thalabard2020butterfly,eyink2020renormalization,bandak2024spontaneous}. If confirmed to occur in fully developed turbulence it would imply that this phenomenon is not merely chaotic, but possesses intrinsic randomness~\cite{eyink2025beyond}. Eulerian spontaneous stochasticity is related to its Lagrangian counterpart describing the separation of trajectories, first understood in the context of the Kraichnan model of passive scalar advection \cite{kraichnan1968small} by Bernard et al. \cite{bernard1998slow}.

In developed fluid turbulence, spontaneous stochasticity is thought to be accompanied by other anomalies that arise in the infinite Reynolds number limit of vanishing regularization. The mean energy dissipation remains finite as viscosity vanishes~\cite{sreenivasan1984scaling,kaneda2003energy,eyink2006onsager,iyer2025turbulence}, sustained by a constant flux of energy through the inertial range~\cite{frisch1995turbulence,alexakis2018cascades}, while the statistics of velocity increments acquire anomalous scaling exponents~\cite{anselmet1984high,she1994universal}. Each anomaly marks a property of the ideal dynamics that is lost in the limit: determinism, time reversibility, and scale invariance, respectively~\cite{valade2024anomalous}. Scale invariance is nevertheless restored in a hidden form for dynamically normalized variables evolving in an intrinsic, state-dependent time~\cite{mailybaev2021hidden,mailybaev2020hidden,mailybaev2022hidden}, one manifestation of which is the scale-invariant statistics of Kolmogorov multipliers~\cite{kolmogorov1962refinement,chhabra1992scale,chen2003kolmogorov}. These anomalies have so far been studied in fluid equations~\cite{thalabard2020butterfly,biferale2018rayleigh,valade2024anomalous,ortizbernal2026spontaneous} and their simplified models~\cite{eyink2015burgers,mattingly2007simple,mailybaev2023arnold} such as shell models of turbulence~\cite{biferale2003shell}.

Shell models reduce these turbulent phenomena to their minimal ingredients. They retain one variable per exponentially spaced wavenumber, coupled by quadratic terms local in scale chosen to conserve energy and a second quadratic invariant~\cite{gledzer1973system,yamada1987lyapunov,lvov1998improved,biferale2003shell}. For instance, the Sabra model reproduces the energy cascade, anomalous dissipation, and intermittency of developed turbulence~\cite{lvov1998improved,biferale2003shell}, exhibits Eulerian spontaneous stochasticity~\cite{mailybaev2016velocity,bandak2024spontaneous,mailybaev2026renormalization}, and possesses hidden scale invariance in its steady state~\cite{mailybaev2021hidden,mailybaev2022shell,mailybaev2023hidden}. However, shell variables are not the degrees of freedom of any physical system, and their governing equations are designed to reproduce the turbulent cascade rather than being equations of motion for a physical system. 

The purpose of this paper is to construct a system with the multiscale structure of a shell model, but whose nonlinearity follows instead from rigid constraints. The idea is inspired by Arnold’s geometric view of ideal hydrodynamics~\cite{arnold1966geometrie,arnold1998topological}. In this framework, both the Euler equations of a free rigid body and those of an ideal incompressible fluid describe geodesic motion with kinetic energy as the metric, evolving on the rotation group in the former case and on the infinite-dimensional group of volume-preserving diffeomorphisms in the latter. A key feature distinguishing the fluid from the rigid body is its infinity of degrees of freedom spanning all scales. Moreover, the ideal fluid equations are scale invariant, a symmetry central to turbulent cascades and the anomalies discussed above. 

Guided by this picture, we introduce a mechanical counterpart consisting of rigid pendula linked without gravity to preserve purely kinetic geodesic motion, with geometrically decreasing lengths and masses chosen to ensure discrete scale invariance across an infinite range of scales.  We call this system \emph{the cascading pendulum}.  It generalizes the canonical deterministic chaos of the double pendulum~\cite{shinbrot1992chaos} to a multiscale chain. Each pendulum supports a smaller one, with rod lengths and masses halving from one link to the next, so that the infinite chain has finite total length and mass. Although no gravitational field is imposed, each subchain feels the acceleration of the larger links as a time-dependent effective gravity in the frame of its suspension point. By contrast, uniform motion of the suspension point has no effect on the subchain, much as uniform sweeping by large eddies does not transfer energy to small ones~\cite{frisch1995turbulence}. This correspondence extends directly to a turbulent cascade, with one link per scale acting as an eddy or shell and its angular velocity setting the local turnover rate. The power delivered through each suspension point then defines the energy flux across scales, while dissipation at the last joint plays the role of viscosity. Unlike in a shell model, the coupling between scales is not designed but follows from rigid mechanical constraints.

Using numerical simulations, we show that the cascading pendulum exhibits Eulerian spontaneous stochasticity, a direct energy cascade with anomalous dissipation, intermittency, and hidden scale invariance. We establish Eulerian spontaneous stochasticity by comparing finite-time distributions of large-scale degrees of freedom as the initial perturbation and the small-scale cutoff are reduced together. From long trajectories in the turbulent regime, we observe a constant energy flux across scales sustaining a finite dissipation rate as the cutoff vanishes, together with intermittent angular-velocity distributions and anomalous scaling exponents. Finally, we observe that distributions of Kolmogorov multipliers given by ratios of angular velocities at adjacent links collapse across both the inertial and dissipation ranges, providing statistical evidence for hidden scale invariance.

\emph{Model and scaling symmetries.}---Consider $N$ point masses joined sequentially by massless rigid rods, with lengths $l_n=2^{1-n}$ and masses $m_n=2^{1-n}$. The position of each mass is determined by the rod angles and the suspension point. No gravitational potential is added, so the Lagrangian is the total kinetic energy subject to fixed rod length constraints,
\begin{equation}
\begin{aligned}
\mathcal L_N&=\frac12\sum_{n=1}^{N}m_n\lvert\dot{\mathbf r}_n\rvert^2,\\
\lvert\mathbf r_n-\mathbf r_{n-1}\rvert&=l_n,\qquad n=1,\ldots,N.
\end{aligned}
\label{eq:lagrangian}
\end{equation}
These constraints couple the motion of the masses and generate the nonlinearity. For a finite chain with fixed suspension, no forcing, and no dissipation, time-translation symmetry leads to conservation of energy and rotational invariance of the chain leads to conservation of total angular momentum. By contrast, any subchain attached to larger links has a moving suspension point $\mathbf r_0(t)$. In a frame moving with that point, its acceleration produces an effective gravity $\mathbf g(t)=-\ddot{\mathbf r}_0(t)$ through which larger links drive smaller ones.

When the unforced chain without dissipation is extended to all integers $n\in\mathbb Z$, it acquires exact scaling symmetries in addition to time-translation and rotational invariance. First, the Lagrangian~\eqref{eq:lagrangian} is invariant under a discrete shift of the scale index by an integer $s$ combined with $\mathbf r_n=2^s\widetilde{\mathbf r}_{n+s}$ and $t=2^{3s/2}\widetilde t$. Second, because the equations of motion are purely kinetic, they also allow an independent constant rescaling of time $t=\alpha\widetilde t$. In general, a finite range of scales, external forcing, and dissipation break these scaling symmetries. Even far from the forcing and dissipation scales, where their direct effects are weak, the steady state can still break self-similarity due to the freedom to rescale space and time independently~\cite{mailybaev2020hidden}, producing the intermittency and hidden scale invariance demonstrated below.

\begin{figure}[tb]
\centering
\includegraphics[width=\columnwidth]{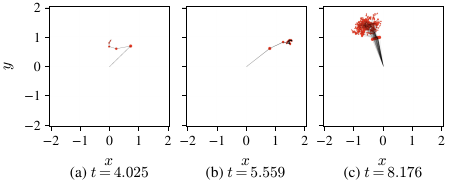}
\caption{Snapshots of the ensemble at (a) $t=4.025$, (b) $t=5.559$, and (c) $t=8.176$. The chains start at rest with randomness restricted to the last-link angle and share the same deterministic forcing. Initially too small to see, the positional uncertainty becomes visible at progressively larger scales. These snapshots illustrate the spread qualitatively, while fixed-time distributions provide the quantitative convergence test.}
\label{fig:ensemble}
\end{figure}

To study turbulent dynamics in a finite chain, we drive the largest link with torque $\tau(t)=\cos t$ and dissipate energy at the last joint according to $\varepsilon=m_Nl_N^2\lvert\dot\theta_N-\dot\theta_{N-1}\rvert^3$, where $m_Nl_N^2=2^{3-3N}$. This dissipation corresponds to a torque quadratic in the relative angular velocity, chosen both for numerical convenience and to preserve the time-rescaling symmetry and the discrete scale shift up to a change in $N$, yielding a hidden-symmetry-invariant cutoff~\cite{mailybaev2023hidden}. With this forcing and dissipation, we conduct two sets of numerical experiments to probe both finite-time unpredictability and stationary turbulent statistics. In the first set of simulations, the chain starts at rest with every link aligned along the $x$ axis except the last, whose angle is drawn uniformly at random. The resulting positional uncertainty in Cartesian coordinates is of order $l_N=2^{1-N}$, and evolving ensembles of such initial conditions allows us to study the convergence of finite-time distributions as $N\to\infty$. Representative configurations of this ensemble are shown in Fig.~\ref{fig:ensemble}. In the second set, we follow a single long trajectory to measure the energy flux and statistics of the turbulent steady state. In both sets of simulations, increasing $N$ serves as the analogue of increasing the Reynolds number, extending the inertial range while reducing both the cutoff length and the small-scale dissipation coefficient. The constrained equations of motion, reduced-chain energy balance, instability analysis, and numerical details are given in the Supplemental Material.

\begin{figure*}[t]
\centering
\includegraphics[width=\textwidth]{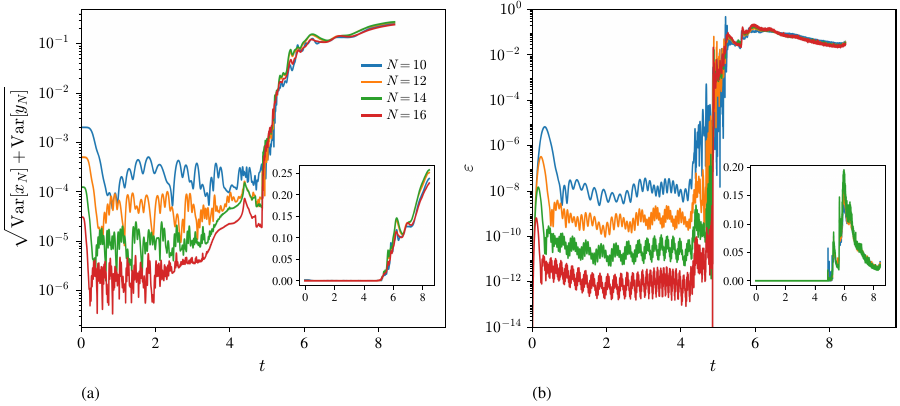}
\caption{Evolution of (a) the standard deviation of the tip position and (b) the ensemble-mean energy dissipation for $N=10\text{--}16$. The initial perturbation is confined to the last link. Following the instability near $t\simeq4.835$, both observables approach nonzero curves with weak cutoff dependence. Main panels use logarithmic vertical axes, whereas insets use linear axes.}
\label{fig:stochasticity}
\end{figure*}

\emph{Eulerian spontaneous stochasticity.}---In the ensemble simulations, the small-scale uncertainty remains microscopic until an abrupt instability sets in at $t_{\mathrm{ins}}\simeq4.835$ (Fig.~\ref{fig:ensemble}). This instability has a simple mechanical origin. Before $t_{\mathrm{ins}}$, the small links remain nearly aligned along a straight line, and the acceleration of the larger links produces an effective gravity $\mathbf g(t)$ pulling along that line. Linearizing the equations of motion around the aligned state yields coupled oscillators whose normal-mode frequencies scale as $(\lvert\mathbf g\rvert/l_n)^{1/2}$ (Supplemental Material, Fig.~S2), so a pulling acceleration stabilizes the chain through rapid small-scale oscillations. When this effective gravity reverses sign at $t_{\mathrm{ins}}$, the aligned subchain becomes an inverted pendulum across many scales~\cite{acheson1993pendulum}, and the oscillatory modes turn into exponentially growing perturbations with growth rates proportional to $(\lvert\mathbf g\rvert/l_n)^{1/2}$. Because shorter links destabilize faster, the corresponding characteristic times $\tau_n\propto(l_n/\lvert\mathbf g\rvert)^{1/2}$ form a convergent geometric series towards small scales. This estimate explains how uncertainty can reach the large scales in a finite time~\cite{lorenz1969predictability,leith1972predictability}, although the subsequent propagation requires the nonlinear dynamics.

In the full nonlinear ensemble simulations, this instability triggers an inverse cascade of error from the smallest links to the large scales, producing Eulerian spontaneous stochasticity. As described above, randomizing only the last-link angle makes the initial positional uncertainty decrease geometrically as $2^{-N}$. For $N=10\text{--}16$, the tip-position standard deviations retain this geometric separation before $t_{\mathrm{ins}}\simeq4.835$. After the instability, the tip-position standard deviations in Fig.~\ref{fig:stochasticity}(a) grow rapidly and collapse onto a common nonzero curve as $N$ increases. Increasing the scale separation thus suppresses the initial uncertainty without suppressing randomness at a fixed time after the onset of instability, which is the defining singular behavior of spontaneous stochasticity.

To test Eulerian spontaneous stochasticity beyond the tip-position spread, we examine whether the finite-time probability distributions of fixed large-scale links converge to nondegenerate limits~\cite{mailybaev2016inviscid,thalabard2020butterfly,bandak2024spontaneous}. Specifically, we compare the angle and angular-velocity PDFs of links 1 and 6 at $t=8.388$. As $N$ increases from 12 to 17, the distributions converge while retaining finite widths. These PDFs are shown in the Supplemental Material, Fig.~S1, where the $L_2$ differences between successive cutoffs quantify this convergence. Together with the tip-position spread, these fixed-link distributions establish the numerical signature of a stochastic limit despite vanishing initial positional uncertainty.

\begin{figure}[b!]
\centering
\includegraphics[width=\columnwidth]{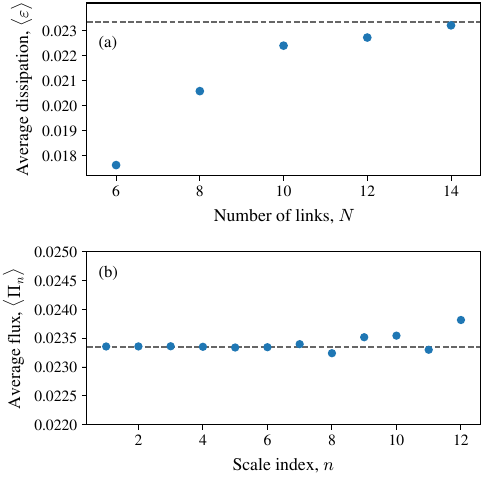}
\caption{Energy balance of the cascading pendulum in the turbulent steady state. (a) Time-averaged dissipation rate $\langle\varepsilon\rangle$ at the last joint as a function of chain length for $N=6\text{--}14$. (b) Time-averaged power $\langle\Pi_n\rangle$ delivered to the reduced chain starting at link $n$ for $N=14$, which defines the energy flux through scale $n$. The dashed horizontal line marks the average flux over $n=1\text{--}6$.}
\label{fig:energy}
\end{figure}

\begin{figure*}[t!]
\centering
\includegraphics[width=0.92\textwidth]{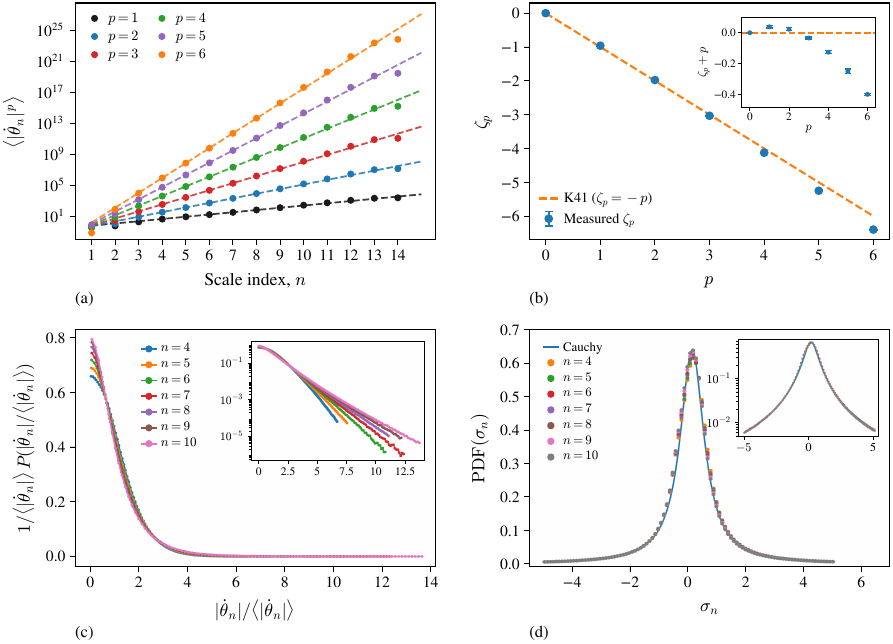}
\caption{Steady-state angular-velocity and multiplier statistics for $N=14$. (a) Angular-velocity structure functions $S_p(n)=\langle\lvert\dot\theta_n\rvert^p\rangle$ for $p=1\text{--}6$, with dashed power-law fits. (b) Measured scaling exponents $\zeta_p$ together with the K41 dimensional prediction $\zeta_p=-p$. Error bars representing the standard error of the slope are smaller than the markers on the main axes and are shown in the inset for the anomalous departure $\zeta_p+p$. (c) Steady-state PDFs of $\lvert\dot\theta_n\rvert$ normalized by their respective means $\langle\lvert\dot\theta_n\rvert\rangle$ for $n=4\text{--}10$, shown on linear axes and on a logarithmic vertical axis in the inset. (d) Steady-state PDFs of the Kolmogorov multipliers $\sigma_n=\dot\theta_{n-1}/\dot\theta_n$ for $n=4\text{--}10$ together with a Cauchy curve for reference, shown on linear axes and on a logarithmic vertical axis in the inset.}
\label{fig:symmetry}
\end{figure*}

\emph{Dissipative anomaly and energy cascade.}---The ensembles also reveal the onset of anomalous dissipation. Before the instability, the mean dissipation rate decreases rapidly as the smallest scale is reduced. After $t_{\mathrm{ins}}$, the dissipation curves in Fig.~\ref{fig:stochasticity}(b) instead approach a common positive function of time, although the coefficient $m_Nl_N^2$ tends to zero geometrically. This provides numerical evidence for the finite-time onset of a dissipative anomaly~\cite{eyink2006onsager} under the chosen regularization. The transition coincides with the growth of ensemble uncertainty, linking both phenomena to the same instability.

The dissipative anomaly persists in the turbulent steady state, as confirmed by our second set of simulations. For $N=6, 8, 10, 12,$ and $14$, the time-averaged dissipation rate approaches a value near $0.023$ (Fig.~\ref{fig:energy}(a)). Across this range the mean dissipation rate changes only modestly even as the coefficient $m_Nl_N^2$ drops by a factor of $2^{24}$, more than seven orders of magnitude. This marked contrast supports a finite dissipation limit~\cite{frisch1995turbulence,iyer2025turbulence} for the selected regularization.

In the turbulent steady state, this persistent dissipation at the smallest link must be sustained by an energy flux across scales. To define this flux directly from the mechanics, consider the reduced chain containing links $m$ through $N$, which is driven by the motion of its suspension point at link $m-1$. The power delivered through that suspension point defines the energy flux $\Pi_m$ into scales $m$ through $N$, and in the steady state its time average balances the mean dissipation rate at the terminal joint. For $N=14$, the measured mean flux is approximately constant across the inertial range (Fig.~\ref{fig:energy}(b)) and agrees with the mean terminal dissipation rate to within a few percent, confirming that energy flows conservatively from the forced large scale to the dissipative cutoff through a mechanical cascade~\cite{alexakis2018cascades}.

\emph{Intermittency and hidden scale invariance.}---Because the ideal equations are scale invariant and the mean energy flux is constant across the inertial range, one might expect the steady-state statistics far from the forcing and dissipation scales to obey K41 self-similarity~\cite{kolmogorov1941local,kolmogorov1991local,frisch1995turbulence}. Under this hypothesis, rescaling each angular-velocity distribution by its mean $\langle\lvert\dot\theta_n\rvert\rangle$ would produce a scale-independent PDF. However, in the cascading pendulum the normalized distributions develop progressively heavier tails towards smaller scales (Fig.~\ref{fig:symmetry}(c)), signaling intermittency and broken statistical scale invariance. Angular-velocity structure functions provide a complementary measure of this intermittency (Fig.~\ref{fig:symmetry}(a)--(b)). We define
\begin{equation}
S_p(n)=\bigl\langle\lvert\dot\theta_n\rvert^p\bigr\rangle\propto l_n^{\zeta_p}\propto 2^{-n\zeta_p}.
\label{eq:structure-functions}
\end{equation}
For constant energy flux and the geometric scaling $m_n=l_n=2^{1-n}$, dimensional analysis gives the K41 prediction $\zeta_p=-p$. The measured exponents stay close to the constant-flux value $\zeta_3=-3$ at third order, but depart nonlinearly from $\zeta_p=-p$ at higher orders. Both the heavy-tailed distributions and the anomalous scaling exponents thus demonstrate the breaking of ordinary statistical scale invariance.

In contrast to the angular velocities themselves, statistical scale invariance is restored for the Kolmogorov multipliers, defined here as the adjacent-link angular-velocity ratios $\sigma_n=\dot\theta_{n-1}/\dot\theta_n$. Across the inertial range, the multiplier distributions at different links collapse onto a single scale-independent curve (Fig.~\ref{fig:symmetry}(d)). Within the hidden-symmetry formulation, this collapse provides a direct statistical signature of restored scale invariance even while the angular-velocity moments display anomalous scaling. Moreover, because the quadratic terminal dissipation preserves these scaling transformations up to a shift of the cutoff $N$, the hidden-symmetry formulation predicts universal, $N$-independent multiplier statistics even in the dissipation range. Indeed, comparing chains of lengths $N=12$, $14$, and $16$ at fixed distance from the terminal link reveals that the multiplier distributions again collapse onto a common profile (Supplemental Material, Fig.~S3). Together, these inertial-range and dissipation-range collapses provide statistical evidence for hidden scale invariance in the cascading pendulum.

\emph{Discussion.}---The cascading pendulum provides a mechanical realization of key phenomena of developed turbulence: Eulerian spontaneous stochasticity, a direct energy cascade with anomalous dissipation, intermittency, and hidden scale invariance. Whereas shell models such as the Sabra model reproduce these phenomena through ad hoc couplings~\cite{biferale2003shell,mailybaev2016velocity,bandak2024spontaneous,mailybaev2022shell}, here they emerge directly from the constrained motion of rigid links and masses. Each scale variable corresponds to an actual mechanical coordinate, and the nonlinear coupling between scales is fixed by the geometry of the chain. Consequently, the roles of geometry, forcing, and dissipation become accessible through controllable modifications of a physical apparatus.

In the laboratory, such an apparatus could be realized as a chain of rigid links moving in a horizontal plane to eliminate gravity, driven at its base with the link angles tracked optically as in double-pendulum experiments~\cite{shinbrot1992chaos,toda2026experimental}. Multiple trials started from initial conditions identical up to measurement error would test the inverse cascade of error, while long recordings would resolve the energy flux together with the angular-velocity and multiplier statistics. A central question for both experiment and theory is how these phenomena depend on the small-scale dissipation. While we do not expect realistic laboratory dissipation such as joint friction or air drag to alter the qualitative turbulent behavior, the precise dependence of the spontaneously stochastic limit on small-scale regularization remains an open question. Recent renormalization-group analyses of multiscale dynamics and shell models provide a natural theoretical framework for addressing this universality~\cite{mailybaev2022spontaneous,mailybaev2023arnold,mailybaev2026renormalization}, and the cascading pendulum offers a concrete physical setting in which to test it.

\begin{acknowledgments}
\emph{Acknowledgments.}---The authors are grateful for many discussions with Gregory Eyink.  The results reported here were obtained at the University of Illinois Urbana-Champaign and the Instituto de Matem\'atica Pura e Aplicada (IMPA) from March 2022 to May 2023. This work was supported by the Simons Foundation through Targeted Grant MPS-662985 ``Revisiting the Turbulence Problem Using Statistical Mechanics.'' D.B. also acknowledges financial support from the Department of Physics and the Institute for Condensed Matter Theory at the University of Illinois Urbana-Champaign, including the Drickamer Research Fellowship. The results presented here, first reported in the 2023 Ph.D.~thesis of D.B.~\cite{bandak2023spontaneous}, have recently been confirmed and extended in several respects by Tuteri and Freitas~\cite{tuteri2026designing}.
\end{acknowledgments}

\bibliography{references}

\ifarxiv
\clearpage

\input{supplement_body}
\fi

\end{document}

%% file: supplement_body.tex
\onecolumngrid
\begin{center}
{\large\bfseries Supplemental Material for ``Turbulent phenomena in a cascading pendulum''}
\end{center}
\vspace{1em}
\setcounter{equation}{0}\setcounter{figure}{0}\setcounter{section}{0}
\renewcommand{\theequation}{S\arabic{equation}}
\renewcommand{\thefigure}{S\arabic{figure}}
\renewcommand{\theHequation}{S\arabic{equation}}
\renewcommand{\theHfigure}{S\arabic{figure}}

This Supplemental Material develops the constrained equations of motion and the energy balance for a reduced chain. The linearized equations describe the instability of the aligned small-scale chain. Additional distributions compare multipliers at fixed distance from the cutoff scale, the relevant comparison for the chosen hidden-symmetry-invariant dissipation~\cite{mailybaev2023hidden}.

\section*{Constrained dynamics and effective gravity}
Let $\mathbf e(\theta)=(\cos\theta,\sin\theta)$ and
$\mathbf e_\perp(\theta)=(-\sin\theta,\cos\theta)$. For a prescribed suspension point $\mathbf r_0(t)$,
\begin{equation}
\mathbf r_i=\mathbf r_0+\sum_{j=1}^{i}l_j\mathbf e(\theta_j),\qquad
\dot{\mathbf r}_i=\dot{\mathbf r}_0+\sum_{j=1}^{i}l_j\dot\theta_j\mathbf e_\perp(\theta_j).
\label{eq:si-positions}
\end{equation}
The sum of the masses carried by rods $j$ and $k$ is
\begin{equation}
M_{jk}=\sum_{i=\max(j,k)}^N m_i
=2^{2-\max(j,k)}-2^{1-N},\qquad
\mu_j=\sum_{i=j}^N m_i.
\label{eq:si-mass}
\end{equation}
For a fixed suspension, the kinetic energy takes the form
\begin{equation}
T=\frac12\sum_{j,k=1}^N G_{jk}(\boldsymbol\theta)\dot\theta_j\dot\theta_k,
\qquad G_{jk}=M_{jk}l_jl_k\cos(\theta_j-\theta_k).
\end{equation}
For finite $N$, the kinetic metric $G$ is positive definite because it expresses the positive Cartesian kinetic energy in independent angular coordinates. With a moving suspension, up to a total time derivative and a function of time, the terms linear in $\dot{\mathbf r}_0$ reduce to
\begin{equation}
\mathcal L_{\mathrm{rel}}=T+\mathbf g(t)\cdot\sum_{j=1}^N\mu_j l_j\mathbf e(\theta_j),
\qquad \mathbf g(t)=-\ddot{\mathbf r}_0(t).
\end{equation}
Thus the moving frame has the dynamics of a pendulum in a time-dependent effective gravity. If $Q_k$ denotes an externally applied generalized torque, the angular equations are
\begin{equation}
\sum_{j=1}^N M_{kj}l_kl_j
\left[\cos(\theta_k-\theta_j)\ddot\theta_j
+\sin(\theta_k-\theta_j)\dot\theta_j^2\right]
=\mu_k l_k\,\mathbf g\cdot\mathbf e_\perp(\theta_k)+Q_k.
\label{eq:si-angular}
\end{equation}
For stationary suspension and $Q_k=0$, time-translation invariance leads to conservation of $T$ and a uniform angular shift leads to conservation of $\sum_k\partial T/\partial\dot\theta_k$. The resulting geodesic dynamics on configuration space provides the mechanical connection discussed in the main text \cite{arnold1966geometrie}.

\section*{Small-scale dissipation and the reduced-chain energy balance}
Write $\Delta\omega=\dot\theta_N-\dot\theta_{N-1}$ and $c_N=m_Nl_N^2=2^{3-3N}$. An internal torque pair with the stated positive dissipation law is
\begin{equation}
Q_{N-1}^{\mathrm d}=c_N\Delta\omega\lvert\Delta\omega\rvert,
\qquad Q_N^{\mathrm d}=-c_N\Delta\omega\lvert\Delta\omega\rvert,
\qquad \sum_k Q_k^{\mathrm d}\dot\theta_k=-c_N\lvert\Delta\omega\rvert^3=-\varepsilon.
\label{eq:si-loss}
\end{equation}
All other dissipative torques vanish. Under constant time rescaling $t=\alpha\widetilde t$, linear viscous dissipation scales as $\alpha^{-1}$ and breaks the $\alpha^{-2}$ homogeneity of Eq.~\eqref{eq:si-angular}, whereas the quadratic torque pair in Eq.~\eqref{eq:si-loss} scales as $\alpha^{-2}$ and preserves time-rescaling invariance. In addition, the prefactor $c_N=m_Nl_N^2=2^{3-3N}$ transforms like $M_{kj}l_kl_j$ under the shift $n\to n+s$ with $N\to N+s$, making the terminal dissipation hidden-symmetry invariant~\cite{mailybaev2023hidden}. With the forcing torque $Q_1^{\mathrm f}=\cos t$ and a fixed suspension, the full-chain energy balance is
\begin{equation}
\frac{dT}{dt}=\dot\theta_1\cos t-\varepsilon.
\end{equation}
For a reduced chain $m,\ldots,N$, define its kinetic energy in the frame moving with $\mathbf r_{m-1}$:
\begin{equation}
T_m=\frac12\sum_{i=m}^N m_i
\left\lvert\sum_{j=m}^{i}l_j\dot\theta_j\mathbf e_\perp(\theta_j)\right\rvert^2.
\end{equation}
The support acceleration supplies generalized forcing torques
$Q_j^{(m)}=-\mu_jl_j\ddot{\mathbf r}_{m-1}\cdot\mathbf e_\perp(\theta_j)$.
For $2\le m\le N-1$, the entire dissipative joint lies inside the reduced chain, and their power defines the flux into that chain:
\begin{equation}
\Pi_m=\sum_{j=m}^{N}Q_j^{(m)}\dot\theta_j,
\qquad \frac{dT_m}{dt}=\Pi_m-\varepsilon.
\label{eq:si-flux}
\end{equation}
This convention assigns positive flux to energy supplied to the smaller-scale subsystem. On an averaging interval $[t_a,t_b]$,
\begin{equation}
\langle\Pi_m\rangle-\langle\varepsilon\rangle
=\frac{T_m(t_b)-T_m(t_a)}{t_b-t_a}.
\end{equation}
Consequently, equality of the mean flux and the mean dissipation rate requires a negligible averaged storage term. The smallest one-link subsystem requires a separate boundary-work term because the other member of the dissipative torque pair lies outside it.

\section*{Linear instability of the aligned chain}
For an aligned subchain, let the effective gravity be longitudinal, $\mathbf g=g_\parallel(t)\mathbf e_x$, and neglect its transverse component in the linear approximation. Equation~\eqref{eq:si-angular} becomes
\begin{equation}
G^{(0)}\ddot{\boldsymbol\theta}+g_\parallel(t)H\boldsymbol\theta=0,
\qquad G^{(0)}_{jk}=M_{jk}l_jl_k,\qquad H_{jk}=\delta_{jk}\mu_jl_j.
\end{equation}
With the acceleration frozen, the generalized eigenvalues $\lambda_q$ of $H\mathbf u_q=\lambda_qG^{(0)}\mathbf u_q$ determine oscillation frequencies $\omega_q^2=g_\parallel\lambda_q$. When $g_\parallel$ changes sign, the corresponding growth rates are $\gamma_q=\sqrt{|g_\parallel|\lambda_q}$. The eigenvalue spectrum shown in Fig.~S2 gives the scale estimate
\begin{equation}
\gamma_n\propto\sqrt{|g_\parallel|/l_n},\qquad
\tau_n\propto\sqrt{l_n/|g_\parallel|},\qquad
\sum_{n=m}^{\infty}\tau_n<\infty
\end{equation}
for a fixed nonzero acceleration magnitude. The finite sum explains the possibility of finite-time amplification from successively smaller scales. Propagation after the perturbations leave the linear regime is a nonlinear process, measured by the ensembles in the main text.

\section*{Numerical methods}
All numerical simulations integrate the constrained angular equations of motion, Eq.~\eqref{eq:si-angular}, with fixed suspension $\mathbf r_0=\mathbf 0$, harmonic forcing $Q_1^{\mathrm f}=\cos t$ on the largest link, and quadratic terminal dissipation Eq.~\eqref{eq:si-loss} at the last joint. We perform two distinct sets of simulations. In the ensemble simulations of Eulerian spontaneous stochasticity, every trajectory starts at rest with $\theta_1=\cdots=\theta_{N-1}=0$ and $\theta_N$ drawn uniformly from $[0,2\pi)$, yielding an initial Cartesian positional uncertainty of order $l_N=2^{1-N}$. We track the tip-position standard deviation and ensemble-mean dissipation over $t\in[0,8.388]$ for $N=10,12,14,$ and $16$, visualize ensemble configurations at $t=4.025,5.559,$ and $8.176$, and compare marginal angle and angular-velocity distributions of links $1$ and $6$ at $t=8.388$ for $N=12,14,15,16,$ and $17$. In the steady-state simulations, a single long trajectory is integrated over $t\in[0,5\times10^4]$ in the turbulent regime to measure the mean dissipation rate for $N=6,8,10,12,$ and $14$, the scale-by-scale energy flux, angular-velocity structure functions, normalized angular-velocity PDFs, and inertial-range multiplier PDFs for $N=14$, and cutoff-relative multiplier PDFs for $N=12,14,$ and $16$. Power-law scaling exponents $\zeta_p$ are obtained by linear regression of $\log_{10}S_p(n)$ across the inertial range ($n=4\text{--}7$), with uncertainties given by the standard error of the slope combined in quadrature with the vertical digitization floor. Because errors at successive scales are correlated and finite-size (infrared and ultraviolet) effects produce systematic deviations from a pure power law, these formal fit uncertainties do not capture the dominant systematic error. The generalized eigenvalue problem of the linearized aligned chain is solved numerically for $N=50$ (Fig.~S2).

\section*{Finite-time distributions and statistical scaling}
The marginal distributions in Fig.~S1 test convergence at fixed links and fixed time, while the initially perturbed link moves to smaller scales as $N$ increases. For two consecutive cutoffs, the displayed diagnostic is the $L_2$ norm of the difference between estimated densities,
\begin{equation}
D_N=\left[\int\bigl(\widehat p_{N+1}(x)-\widehat p_N(x)\bigr)^2\,dx\right]^{1/2}.
\end{equation}
These tests probe marginal distributions at large scales rather than the full path-space measure over trajectories. Angles are retained without reduction modulo $2\pi$.

For the time-averaged angular-velocity moments, a constant-flux dimensional hypothesis gives
\begin{equation}
S_p(n)\propto\langle\varepsilon\rangle^{p/3}m_n^{-p/3}l_n^{-2p/3}
\propto l_n^{-p}\propto 2^{np},
\end{equation}
so the dimensional exponent in the convention of the main text is $\zeta_p=-p$~\cite{kolmogorov1941local,frisch1995turbulence}. Deviations of $\zeta_p$ from $-p$ and changing normalized PDF tails characterize intermittency. The collapse of the Kolmogorov-multiplier PDFs for $\sigma_n=\dot\theta_{n-1}/\dot\theta_n$ tests restored statistical scale invariance in relative variables. A hidden symmetry of the complete normalized dynamics would additionally concern joint and temporal statistics \cite{mailybaev2020hidden,mailybaev2022shell}.

The cutoff-relative distributions in Fig.~S3 compare different chain lengths at fixed distance from the cutoff scale. Because the quadratic terminal dissipation preserves the time-rescaling and cutoff-shift symmetries of Eq.~\eqref{eq:si-angular}, the hidden-symmetry formulation predicts that dissipative intermittency is eliminated in multiplier variables, so the PDFs depend only on the distance from the terminal link and become independent of $N$ once the cutoff is well separated from the forcing scale~\cite{mailybaev2023hidden}. The collapse observed in Fig.~S3 confirms this prediction even though the dissipation rate itself becomes increasingly intermittent as $N$ grows.
\clearpage

\begin{figure}[htbp]
\centering
\includegraphics[width=\textwidth]{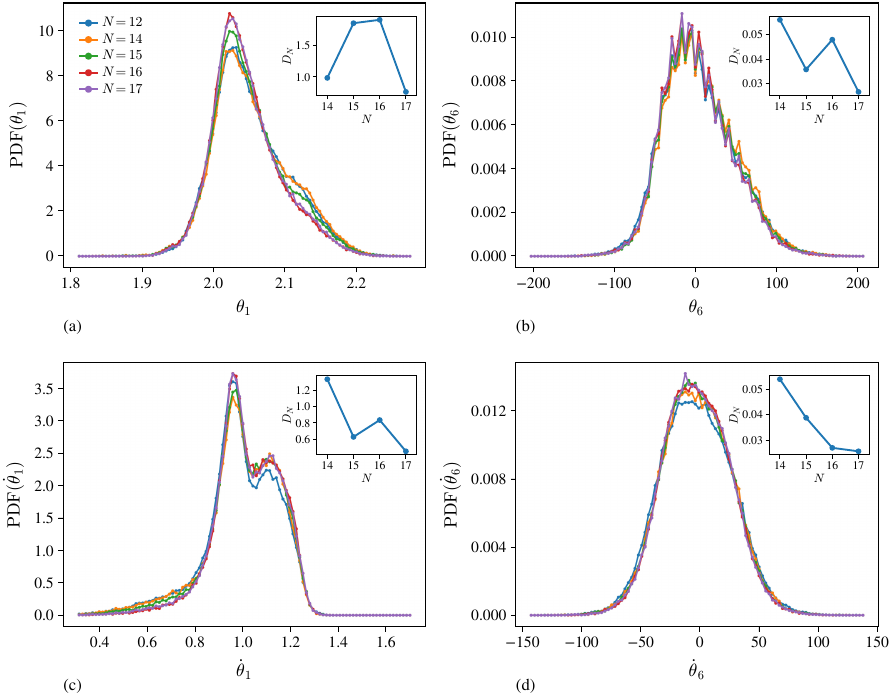}
\caption{Finite-time marginal distributions at $t=8.388$ for $N=12\text{--}17$. Angles appear in the upper panels and angular velocities in the lower panels, while the left and right columns correspond to links 1 and 6. Angles retain complete rotations. Insets compare successive cutoffs using the $L_2$ difference between estimated PDFs.}
\label{fig:si-pdfs}
\end{figure}

\clearpage

\begin{figure}[htbp]
\centering
\includegraphics[width=0.55\textwidth]{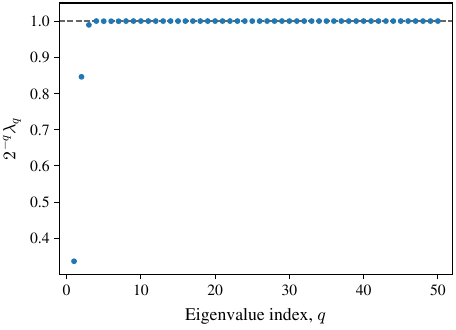}
\caption{Eigenvalue spectrum of the linearized aligned-chain dynamics. The eigenvalues are plotted against an integer mode index $q$, with the factor $2^{-q}$ removing the dominant geometric growth. The spectrum supports instability rates proportional to the inverse square root of link length.}
\label{fig:si-spectrum}
\end{figure}

\clearpage

\begin{figure}[htbp]
\centering
\includegraphics[width=\textwidth]{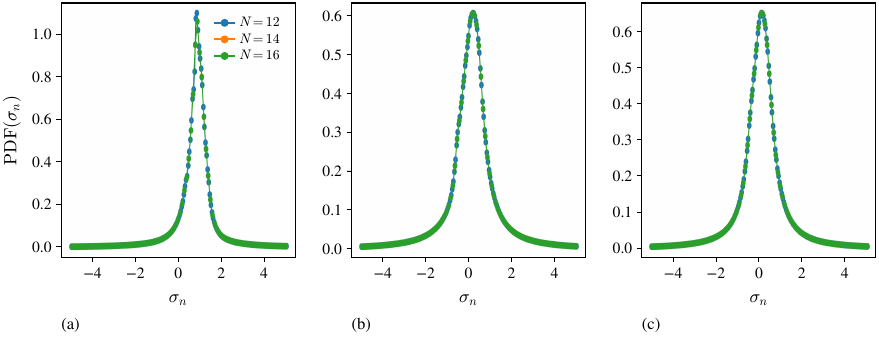}
\caption{Multiplier PDFs for $\sigma_n=\dot\theta_{n-1}/\dot\theta_n$ at different small-scale cutoffs, compared at fixed distance from the cutoff scale. Panels (a)--(c) correspond to links $n=N$, $n=N-1$, and $n=N-2$, respectively. The collapse is a property of the hidden-symmetry-invariant dissipation and does not imply independence from an arbitrary dissipation law~\cite{mailybaev2023hidden}.}
\label{fig:si-cutoff}
\end{figure}